\documentclass[letterpaper, 10pt, conference]{./docstyle/ieeeconf}
\IEEEoverridecommandlockouts
\usepackage{amsmath, amsthm, amsfonts, amssymb, bbm, mathtools, mathrsfs, accents}
\usepackage{cite, arydshln, verbatim}
\usepackage{algpseudocode}
\usepackage{algorithm}
\usepackage{listings}
\usepackage{multirow}
\usepackage{etoolbox}
\usepackage{graphicx}
\usepackage{xspace}
\usepackage{xcolor}
\usepackage{tikz}
\usepackage{hyperref}
\usetikzlibrary{arrows.meta, positioning, fit, calc}

\newcommand{\lowtilde}[1]{\accentset{\sim}{#1}}

\definecolor{ibmblue}{HTML}{648FFF}
\definecolor{ibmpurple}{HTML}{785EF0}
\definecolor{ibmpink}{HTML}{DC267F}
\definecolor{ibmgreen}{HTML}{009E73}
\definecolor{ibmorange}{HTML}{FE6100}
\definecolor{ibmyellow}{HTML}{FFB000}

\newcommand{\thickhline}{\noalign{\hrule height.8pt}}

\makeatletter
    \newcommand*{\convertto}[2][in]{\strip@pt\dimexpr #2*65536/\number\dimexpr 1#1{} #1}
\makeatother

\newcommand{\bname}{\textsc{KoTo.m}\xspace}

\begin{document}

\title{Implementation aspects of Koopman models for control – A tutorial}

\author{Alex Erdin$^{1,*}$, Janani Venkatasubramanian$^{1,*}$, Lea Bold$^{2}$, Karl Worthmann$^2$,\\ Mircea Lazar$^3$, Timm Faulwasser$^1$
\thanks{A.\ Erdin, J.\ Venkatasubramanian, and L.\ Bold are thankful for support within the research unit ALeSCo – Active Learning in Systems and Control (FOR 5785  – project-ID 535860958) by the German Research Foundation (DFG, Deutsche Forschungsgemeinschaft).}
\thanks{$^1$ A.\ Erdin, J.\ Venkatasubramanian and T.\ Faulwasser are with the Institute of Control Systems, Hamburg University of Technology, 21073 Hamburg, Germany. (e-mail: \{alex.erdin, janani.venkatasubramanian\}@tuhh.de,  timm.faulwasser@ieee.org)}
\thanks{$^2$ L.\ Bold and K.\ Worthmann are with the Optimization-based Control Group, Institute of Mathematics, Ilmenau University of Technology, 98693 Ilmenau, Germany. (e-mail: \{lea.bold, karl.worthmann\}@tu-ilmenau.de)}
\thanks{$^3$ M.\ Lazar is with the Department of Electrical Engineering, Eindhoven University of Technology, 5612 AE Eindhoven, The Netherlands. (e-mail: m.lazar@tue.nl)}
\thanks{$^*$ A.\ Erdin and J.\ Venkatasubramanian contributed equally to this work.}}
\maketitle

\begin{abstract}
    Koopman operator theory has become very popular for its linear perspective on nonlinear systems. However, its extension to control systems is comparatively recent and still under active development. The resulting methods lack a streamlined implementation and a fair comparison on real-world systems, leaving practitioners with little guidance on their application. We address this gap by implementing four Koopman-based control models, namely linear extended dynamic mode decomposition with control (EDMDc), bilinear EDMDc, the generalised Koopman (GeKo) operator, and the Koopman control family (KCF), on the Temperature Control Lab, a real-world system consisting of two thermally coupled heaters with mildly nonlinear dynamics. To this end, we provide the modular Koopman \textsc{Matlab}-toolbox \bname. We evaluate the identified predictors in terms of data efficiency as well as single- and multi-step prediction accuracy. Further, we provide guidelines for delay embeddings, the choice of observables and the selection of a suitable Koopman form.
\end{abstract}


\section{Introduction}
Nonlinear systems are ubiquitous in engineering, and accurate models are essential for their analysis and control. As mechanistic models of systems are often laborious to derive and calibrate, learning nonlinear dynamical systems from data offers an alternative. However, obtaining reliable data-driven models in the presence of nonlinearities and noise remains challenging \cite{schoukens2019nonlinear}. Highly flexible black-box models such as (deep) neural networks can capture complex dynamics, yet they usually lack the structure that is required for systematic analysis and control design \cite{bonassi2022recurrent}. Linear models, in contrast, are supported by a rich theoretical foundation for analysis and control design \cite{hespanha2009linear}. However, they are only valid locally around an operating point. Koopman operator theory offers a framework for bridging these perspectives.

The Koopman operator represents a nonlinear system through the evolution of observables, i.e., functions of the state, rather than through the state itself \cite{koopman1931hamiltonian, mezic2005spectral, rowley2009spectral}. The representation is linear but generally infinite-dimensional. In practice, a finite-dimensional approximation is obtained by lifting the state with a limited, finite number of (nonlinear) observables \cite{brunton2016invariant}. Several data-driven methods exist to identify a linear model in this lifted space, including Extended Dynamic Mode Decomposition (EDMD) \cite{williams2015data}. For a comprehensive overview of the theoretical foundations and identification methods used in this work, we refer the reader to surveys \cite{mezic2026koopman, strasser2026overview} and the references therein.

EDMD was initially developed for autonomous dynamical systems; control applications, however, require the Koopman operator to be extended to systems with inputs. Several approaches have been proposed for this purpose, of which we consider the following four in this work: $\mathrm{i)}$ linear EDMDc \cite{korda2018linear, proctor2018generalizing}, $\mathrm{ii)}$ bilinear EDMDc \cite{williams2016extending, bruder2021advantages}, $\mathrm{iii)}$ the generalized Koopman (GeKo) operator \cite{lazar2026product}, and $\mathrm{iv)}$ the Koopman control family (KCF) \cite{haseli2026modeling}. These approaches differ in how the input enters the lifted model, from an additive linear term in linear EDMDc, to state-input products in Bilinear EDMDc, and lifted inputs in GeKo and KCF. If the state dictionary contains the constant function, both GeKo and KCF contain the linear and bilinear models as special cases. These four approaches offer different trade-offs between expressiveness, identification effort and suitability for control design. In practice, however, these trade-offs remain largely unexplored since most Koopman-based control results are demonstrated in simulation.

Experimental studies of Koopman-based control exist, mainly in robotics \cite{abraham2019active, bruder2020data, mamakoukas2021derivative}, but they typically consider methods that are tailored to their applications and do not provide comparative results. Recently, a unified implementation of the four aforementioned approaches was compared on numerical examples \cite{mezic2026koopman}. To the best of our knowledge, these approaches have not yet been compared side by side on a real system, where measurement noise, limited data, and unmodeled dynamics affect both identification and control. Practitioners are thus left with little guidance on method selection, data collection and expected performance.

In this paper, we take a first step towards closing this gap through an experimental comparison of the four Koopman-based modelling approaches on the Temperature Control Lab (TCLab) \cite{park2020benchmark}. The TCLab is a compact Arduino-based thermal system consisting of two closely-coupled heaters equipped with temperature sensors. Its dynamics are only mildly nonlinear, primarily due to radiative heat transfer effects. Its low cost and accessibility make the TCLab a suitable benchmark, on which practical aspects such as data collection, delay embedding, and model selection can be studied reproducibly. Our contributions are as follows. First, we provide \bname, a modular \textsc{Matlab} toolbox that extends the code accompanying \cite{mezic2026koopman}\footnote{\bname is available at \url{https://github.com/alesco-research/koto}. \bname builds on and extends the code accompanying the tutorial paper~\cite{mezic2026koopman}, which is available at \url{https://github.com/KOT-tutorial/CDC26}.} with a common interface for all four Koopman approaches and support for delay embedding. Secondly, we apply \bname to the TCLab, and evaluate the identified models in terms of single- and multi-step prediction accuracy and data efficiency, complemented by a simulated extension with a bilinear fan input. Finally, we discuss practical guidelines for delay embedding, the choice of observables and Koopman form. Thus, this work serves as a first step towards a systematic comparison on more strongly nonlinear systems.

The remainder of this paper is organised as follows. In Section \ref{sec:koopman}, we first provide preliminaries regarding Koopman operator theory and Koopman methods for control systems. In Section \ref{sec:experiment}, we describe the experimental setup on the TCLab, present the results, including a simulated extension with a fan, and discuss practical guidelines. Finally, Section~\ref{sec:conclusion} concludes the paper.

\noindent\textbf{Notation}. For $n \in \mathbb{N}_{>0}$, let $[n] := \{1, \ldots, n\}$. For a matrix $M$, $[M]_{i,j}$ denotes its $(i,j)$-th entry, $[M]_{:,j}$ its $j$-th column, $M^\top$ its transpose, $M^\dagger$ its Moore--Penrose inverse, and $\|M\|_{\mathrm{Fr}}$ its Frobenius norm. The Kronecker product operator is denoted by $\otimes$. For matrices $P \in \mathbb{R}^{a \times N}$ and $Q \in \mathbb{R}^{b \times N}$, the column-wise Khatri--Rao product $P \odot Q \in \mathbb{R}^{ab \times N}$ has the $j$-th column $[P]_{:, j} \otimes [Q]_{:, j}$. For functions $g_1, g_2$ and data points $\{x_j\}_{j \in [N]}$, the empirical inner product is $\langle g_1, g_2 \rangle := \frac{1}{N}\sum_{j=1}^{N} g_1(x_j)\,\overline{g_2(x_j)}$, where $\overline{\,\cdot\,}$ denotes complex conjugation. For a stacked vector of functions $\Psi = (\psi_1, \ldots, \psi_n)$ and a function $g$, the inner product is applied componentwise, i.e., $\langle \Psi, g \rangle := [\langle \psi_1, g \rangle, \ldots, \langle \psi_n, g \rangle]^\top$.
\section{Koopman methods for control systems}\label{sec:koopman}
In this section, we briefly recap the required background on Koopman operator theory to introduce the four data-driven approaches used in this work to generate data-driven surrogate models for Koopman control. Furthermore, we discuss delay embeddings and the distinction between single-step and multi-step prediction. For a comprehensive treatment of the underlying theory, we refer the reader to \cite{mezic2026koopman}.

\subsection{Koopman operator theory}

Consider a discrete-time dynamical system
\begin{align}\label{eq:uc_nonlin_sys}
    x_{k+1} = F(x_k),
\end{align}
where $x_k \in \mathbb{R}^n$ is the state, $x_{k+1}$ is the successor state, and $F: \mathbb{R}^n \to \mathbb{R}^n$ is a possibly nonlinear map. Koopman operator theory views the dynamical system \eqref{eq:uc_nonlin_sys} through the lens of observables, i.e., functions $g: \mathbb{R}^n \to \mathbb{K}$ belonging to some function space $\mathcal{F}(\mathbb{R}^n)$, where the field $\mathbb{K}$ denotes either real or complex numbers, i.e., $\mathbb{K}=\mathbb{R}$ or $\mathbb{K}=\mathbb{C}$. The Koopman operator~\cite{koopman1931hamiltonian} is defined by
\begin{align}
    \mathcal{K}g=g \circ F,
\end{align}
i.e., for every state $x \in \mathbb{R}^n$, the observable $g \in \mathcal{F}(\mathbb{R}^n)$ evaluated at the successor state $F(x)$ equals the propagated observable $\mathcal{K}g: \mathbb{R}^n \rightarrow \mathbb{K}$ evaluated at $x$. 
The Koopman operator is linear meaning that Koopman operator theory allows for an equivalent linear description of the nonlinear map $F$, which is, however, infinite dimensional in general. Additional properties of the Koopman operator, such as boundedness, depend on the choice of function space and the regularity of the dynamics, see, e.g., \cite{mezic2026koopman} and the references therein.

\subsection{Extended Dynamic Mode Decomposition (EDMD)}\label{subsec:edmd}

Since the Koopman operator is generally infinite dimensional, it is approximated by a finite-dimensional representation. EDMD is a widely used method that approximates the Koopman operator from snapshot data in a finite-dimensional function space $\mathbb{V} = \mathrm{span}\{\psi_1, \ldots, \psi_q\} \subset \mathcal{F}(\mathbb{R}^n)$, spanned by a set of \textit{a priori}-chosen basis functions $\psi_i: \mathbb{R}^n \to \mathbb{K}$, $i \in [q]$. We define $\Psi \coloneqq (\psi_1, \ldots, \psi_q)$ \cite{williams2015data}. Given a data set $\{(x_j, y_j = F(x_j) \mid j \in [N]\}$\footnote{The data points $x_j$, $j \in [N]$, are typically contained in a bounded set $\Omega \subset \mathbb{R}^n$, see \cite{strasser2026overview} for further details.}, the dictionary evaluated at the data points is collected in the matrices $[\Psi_X]_{i,j} = \psi_i(x_j)$ and $[\Psi_Y]_{i,j} = \psi_i(y_j)$. EDMD fits a linear map between the lifted data by solving the least-squares problem
\begin{align}\label{eq:edmd}
    \min_{K \in \mathbb{K}^{q \times q}} \|\Psi_Y - K \Psi_X\|_{\mathrm{Fr}}^2.
\end{align}
The closed-form solution is the EDMD estimate $K_\Psi = \Psi_Y \Psi_X^\top (\Psi_X \Psi_X^\top)^\dagger$. Based on $K_\Psi$, the Koopman operator is approximated by
\begin{align}\label{eq:edmd_pred}
    \widehat{\mathcal{K}} = \Psi^\top K_\Psi^\top T_\Psi^{-1} \langle \Psi, \cdot \rangle,
\end{align}
where $[T_\Psi]_{i,j} = \langle \psi_i, \psi_j \rangle$. In particular, we assume that the functions $\psi_i$ are linearly independent, that $N \gg q$, and that $\Psi_X$ has full row rank, which implies that $T_\Psi$ is invertible. For any observable $g \in \mathcal{F}(\mathbb{R}^n)$, the one-step prediction is then given by $(\mathcal{K}g)(x) \approx \Psi(x)^\top K_\Psi^\top c$ with coefficient vector $c = T_\Psi^{-1}\langle \Psi, g \rangle$. Equivalently, EDMD yields a linear surrogate model in the lifted state $z_k = \Psi(x_k) \in \mathbb{K}^q$,
\begin{align}\label{eq:edmd_lifted}
    z_{k+1} = K_\Psi z_k,
\end{align}
where typically $q > n$, from which observables are recovered via $g \approx c^\top z$. The error of this approximation stems from two main sources. First, a projection error arises since the finite-dimensional observable space $\mathbb{V}$ is generally not Koopman invariant, see~\cite{zhang2023quantitative} for an error analysis using a finite-element dictionary. Second, an estimation error arises from using finitely many data points. While convergence in the infinite-data limit has been shown in~\cite{korda2018convergence}, probabilistic finite-data error bounds are more recent, see ~\cite{philipp2026variance} for an overview and ~\cite{nuske2023finite} an extension to systems with inputs. Uniform error bounds in the $L^\infty$-norm for kernel-based Koopman approximations have been established in \cite{kohne2025error} and have been extended to control systems, particularly for bilinear EDMDc~\cite{bold2025kernel}.

\subsection{Koopman methods for control systems}\label{sec:koopman_control}

Consider the discrete-time dynamical system
\begin{align}\label{eq:c_nonlin_sys}
    x_{k+1} = F(x_k, u_k),
\end{align}
with state $x_k \in \mathbb{R}^n$ and input $u_k \in \mathbb{U} \subseteq \mathbb{R}^m$. 
In comparison to the autonomous dynamics~\eqref{eq:uc_nonlin_sys}, the successor state depends, in addition, on the input. Therefore, extending EDMD to this setting requires a choice of how the input enters the lifted model. In the following, we summarise the four approaches considered in this work, all of which are identified from data
\[
    \left\{(x_j, u_j, x_j^+) \mid x_j^+ = F(x_j, u_j), j \in [N]\right\}
\]
The corresponding input matrix is defined by $[U]_{:,j} = u_{j}$, with $\Psi_X$, $\Psi_Y$ defined as in Section~\ref{subsec:edmd}.

\noindent\textbf{Linear EDMDc}.
Linear EDMD with control (EDMDc~\cite{korda2018linear, brunton2016invariant, williams2016extending, surana2016koopman}) provides a particularly simple representation of a Koopman-based surrogate system. The lifted linear model \eqref{eq:edmd_lifted} is augmented with a linear input term, yielding the linear Koopman predictor
\begin{align}\label{eq:lin_edmdc}
    z_{k+1} = A z_k + B u_k,\; A \in \mathbb{R}^{q \times q}, \; B \in \mathbb{R}^{q \times m},
\end{align}
with lifted state $z_k = \Psi(x_k)$. Analogously to \eqref{eq:edmd}, the matrices $A$ and $B$ follow from the least-squares problem
\begin{align}\label{eq:lin_edmdc_ls}\nonumber
    [A \; B] &= \arg\min_{A,B} \|\Psi_Y - A \Psi_X - B U\|_{\mathrm{Fr}}^2\\
    &= \Psi_Y W^\top (W W^\top)^\dagger,
\end{align}
with $W := [\Psi_X^\top \; U^\top]^\top$, which recovers the autonomous EDMD estimate for $B = 0$. The Koopman predictor~\eqref{eq:lin_edmdc} is affine linear in the lifted state and the input. 
We point out that the effect of the input is independent of the state, which significantly limits the class of systems which can be exactly represented, see~\cite{shang2026existence,heeg2026limitations}.

\noindent\textbf{Bilinear EDMDc}. Bilinear EDMDc~\cite{williams2016extending, bruder2021advantages} addresses the limitation of linear EDMDc~\cite[Subsection~3.1]{strasser2026overview} by introducing products between state observables and inputs to \eqref{eq:lin_edmdc}, yielding the bilinear Koopman predictor
\begin{align}\label{eq:bilin_edmdc}
    z_{k+1} = A z_k + B u_k + \sum_{j=1}^{m} N_j z_k u_{k,j}
\end{align}
with $N_j \in \mathbb{R}^{q \times q}$, where $u_{k,j}$ denotes the $j$-th component of $u_k$. Using the column-wise Khatri--Rao product $\odot$, the bilinear regressors are collected in the regressor matrix $\Theta := [\Psi_X^\top \; U^\top \; (U \odot \Psi_X)^\top]^\top$, and the parameters follow, analogously to \eqref{eq:lin_edmdc_ls}, from
\begin{align}\label{eq:bilin_edmdc_ls}
    [A \; B \; N_1 \; \cdots \; N_m] = \Psi_Y \Theta^\top (\Theta \Theta^\top)^\dagger.
\end{align}
In contrast to \eqref{eq:lin_edmdc}, the effect of the input on $z_{k+1}$ now depends on the lifted state, which allows for capturing more complex dynamical systems than the linear surrogate model. For a fixed input, the predictor remains affine linear in $z$, and for a fixed lifted state, it remains affine linear in $u$; however, it is no longer jointly linear in $(z,u)$.

\noindent\textbf{Generalized Koopman (GeKo) operator}.
The GeKo approach~\cite{lazar2026product} treats the input in the same way as the state, i.e., through observable functions of its own, rather than as an exogenous signal. Let $\mathcal{F}_x$ and $\mathcal{F}_u$ denote suitable Hilbert spaces of state and input observable functions, respectively. Then, the lifted observable space is the tensor product of Hilbert spaces $\mathcal{F}:= \mathcal{F}_x \otimes \mathcal{F}_u$, given by the closure of the span of all products of a state observable and an input observable. The GeKo operator $\mathcal{K}: \mathcal{F}_x \to \mathcal{F}$ is then defined by $(\mathcal{K} g^x)(x, u) = g^x(F(x, u)),\, g^x \in \mathcal{F}_x$, where we assume $g^x \circ F \in \mathcal{F}$. In practice, $\mathcal{K}$ is approximated using the state dictionary $\Psi$ (see Section~\ref{subsec:edmd}) and an input dictionary $\Psi^u = (\psi_1^u, \ldots, \psi_{q_u}^u)$, $\psi_j^u: \mathbb{U} \to \mathbb{R}$, $j \in [q_u]$. Given the lifted state $z_k$ and the lifted input $v_k = \Psi^u(u_k) \in \mathbb{R}^{q_u}$, the GeKo predictor is given by
\begin{align}\label{eq:geko}
    z_{k+1} = K (z_k \otimes v_k),\, K \in \mathbb{R}^{q \times q q_u},
\end{align}
i.e., the lifted state evolves linearly in the Kronecker product $z \otimes v$. With the lifted inputs in $[V]_{j,\ell} = \psi_j^u(u_{\ell})$, the $\ell$-th column of $\Psi_X \odot V$ is equal to $z_{\ell} \otimes v_{\ell}$, and the least-squares estimate follows, analogously to \eqref{eq:bilin_edmdc_ls}, from
\begin{align}\label{eq:geko_ls}
    K = \Psi_Y (\Psi_X \odot V)^\top \big( (\Psi_X \odot V)(\Psi_X \odot V)^\top \big)^\dagger.
\end{align}
For $\Psi^u(u) = [1,\, u_1,\, \ldots,\, u_m]^\top$ and a state dictionary containing the constant function, \eqref{eq:geko} recovers the bilinear predictor \eqref{eq:bilin_edmdc} and, as a further special case, the linear predictor \eqref{eq:lin_edmdc} for $N_j=0$ (see \eqref{eq:bilin_edmdc}) \cite{mezic2026koopman}.

\noindent\textbf{Koopman Control Family (KCF)}.
For a fixed input $u \in \mathbb{U}$, the map $F_u := F(\cdot, u)$ defines an autonomous system of the form \eqref{eq:uc_nonlin_sys} with an associated Koopman operator $\mathcal{K}_u$~\cite{williams2016extending}. By considering all choices of inputs, the KCF is the family $\{\mathcal{K}_u\}_{u \in \mathbb{U}}$~\cite{haseli2026modeling}. If the subspace spanned by the dictionary, $\mathbb{V}=\mathrm{span}(\Psi)$, is invariant under all $\mathcal{K}_u$, the lifted state evolves according to the input-state separable form
\begin{align}\label{eq:kcf}
    \Psi(x_{k+1}) = \mathcal{A}(u_k)\,\Psi(x_k),
\end{align}
where the input enters through a general matrix-valued function $\mathcal{A}: \mathbb{U} \to \mathbb{R}^{q \times q}$. Following \cite{mezic2026koopman}, $\mathcal{A}(u)$ is identified via the augmented lift $\Upsilon(x,u) = [I_q \; G(u)^\top]^\top \Psi(x) \in \mathbb{R}^s$ with $G: \mathbb{U} \to \mathbb{R}^{(s-q) \times q}$. In this work, $G(u) \coloneqq \lowtilde{v} \otimes S$ is the bilinear input term, which couples the lifted retained input $\lowtilde{v} \coloneqq \Psi^u(\lowtilde{u})$ to a subset of the lifted state $z^c = Sz$, selected by the selection matrix $S$. The retained input $\lowtilde{u}$ excludes input values that remain constant over time, e.g., a constant exogenous input or a bias term in a polynomial lifting. Evaluating $\Upsilon$ on the data yields the regressor matrix $\Theta := [\Psi_X^\top \; (\lowtilde{V} \odot S\Psi_X)^\top]^\top$, where $\lowtilde{V}$ collects the rows of $V$ belonging to the retained input observables. Since the top block of $\Upsilon$ is the identity, only the first $q$ rows of the EDMD estimate of the augmented system are required, which follow, analogously to \eqref{eq:geko_ls}, from
\begin{align}\label{eq:kcf_est}
    \big[\lowtilde{A}_{11}\; \lowtilde{A}_{12}\big] = \Psi_Y \Theta^\top (\Theta \Theta^\top)^\dagger,
\end{align}
with the autonomous part $\lowtilde{A}_{11} \in \mathbb{R}^{q \times q}$ and the input-coupling part $\lowtilde{A}_{12} \in \mathbb{R}^{q \times (s-q)}$, such that $\mathcal{A}(u) \approx \lowtilde{A}_{11} + \lowtilde{A}_{12}\, G(u)$. The KCF predictor then reads
\begin{align}\label{eq:kcf_pred}
    z_{k+1} = \lowtilde{A}_{11} z_k + \lowtilde{A}_{12} (\lowtilde{v}_k \otimes z_k^c),
\end{align}
i.e., selected components of the state are only coupled to selected non-constant input values~\cite{mezic2026koopman}. Since $\mathcal{A}(u)$ may depend arbitrarily on $u$, \eqref{eq:kcf} generalizes both the linear and bilinear predictors \cite{haseli2026modeling}. If $\mathbb{V}$ is not invariant, we use the data-driven parameterization of $\mathcal{A}(u)$ proposed in \cite{mezic2026koopman}, which yields \eqref{eq:kcf_pred}. Up to a permutation of regressors, \eqref{eq:kcf_pred} is a GeKo predictor with a sparsity pattern imposed on $K$ which coincides with \eqref{eq:geko} for $S = I$ and $\Psi^u(u) = [1\; u^\top]^\top$.

Table~\ref{tab:differentKoopmanForms} summarises the four Koopman forms considered in this work, including their predictors and whether the input enters in its raw or lifted form.

\begin{table}[ht]
    \centering
    \renewcommand\arraystretch{1.6}
    \caption{The different Koopman forms compared in this work} \label{tab:differentKoopmanForms}
    \begin{tabular}{@{}l@{\;}l@{\;}l@{}}
        \thickhline 
        \textbf{Form} & \textbf{Predictor}                                          & \textbf{Input} \\
        \hline
        Linear        & $z_{k+1} = A z_k + B u_k$                                   & raw, affinely \\
        Bilinear      & $z_{k+1} = A z_k + B u_k + \sum_{j} N_j z_k\, u_{k,j}$          & raw, bilinearly \\
        GeKo          & $z_{k+1} = K (z_k \otimes v_k)$                             & lifted, full coupling \\
        KCF           & $z_{k+1} = \lowtilde{A}_{11} z_k + \lowtilde{A}_{12} (\lowtilde{v}_k \otimes z_k^c)$ & lifted, coupled to subset \\
        \thickhline  
    \end{tabular}
\end{table}

\subsection{Delay Embeddings}\label{subsec:delay}

In many applications, only an output $y_k=h(x_k) \in \mathbb{R}^p$ is measured. Delay embeddings~\cite{takens2006detecting} provide a remedy by stacking the current and past measurements, see~\cite{korda2018linear,iacob2025learning,strasser2026koopman} for respective extensions of surrogate models (with inputs) using Koopman operator theory.  
For $r_y,\ r_u \in \mathbb{N}$ delays, the delay-embedded state is
\begin{equation}\label{eq:delaystate}
    \zeta_k \coloneqq \begin{bmatrix} y_k^\top & \cdots & y_{k-{r_y}}^\top & u_{k-1}^\top & \cdots & u_{k-{r_u}}^\top \end{bmatrix}^\top,
\end{equation}
and the dictionary is evaluated on $\zeta_k$ instead of $x_k$, i.e., $z_k = \Psi(\zeta_k)$. Replacing $x_k$ with $\zeta_k$ does not change any of the methods in Section~\ref{sec:koopman_control}. The current input $u_k$ is excluded from $\zeta_k$ because it enters through the input term of each model.

\subsection{Single-step vs. multi-step prediction}
Predictions over multiple time steps can be obtained either by a multi-step approach or by a single-step approach with repeated reprojection. 
In single-step prediction, each lifted state $\widehat{z}_{k}$ is predicted from the true previous outputs and inputs, i.e., from $z_{k-1} = \Psi(\zeta_{k-1})$ and $v_{k-1} = \Psi^u(u_{k-1})$. In the multi-step approach, the prediction is rolled out recursively, starting from the true $\{y_k\}_{k=0}^{r_y-1}$ and driven by the true input sequence $\{u_k\}_{k\geq 0}$, such that each step is predicted from the previous predicted lifted state $\widehat{z}_k$. However, since the finite-dimensional observable space $\mathbb{V}$ is generally not Koopman invariant, the predicted lifted state $\widehat{z}_k$ does not necessarily correspond to an actual lifted state $\Psi(x)$ for $x \in \mathbb{R}^n$. Consequently, errors may accumulate over the prediction horizon. Alternatively, single-step prediction can be used, where the predicted lifted state is mapped back to the state space and subsequently lifted again before the next step. This additional step ensures that the prediction always starts from a lifted state of the form $\Psi(x)$, rather than from an arbitrary $z \in \mathbb{R}^q$, see, e.g., \cite{van2023reprojection}.
\section{Experimental results and study} \label{sec:experiment}
In this section, we showcase \bname and the four Koopman methods it implements on the TCLab, a thermal benchmark system with mild nonlinearities. We first introduce the experimental setup and discuss the chosen lifting. We then study the effect of the lifting, as well as the length of training data on the single- and multi-step prediction errors. As a baseline, we use a linear data-driven predictor based on Willems' Fundamental Lemma~\cite{willems2005note,markovsky2008data}.

\subsection{Temperature Control Lab (TCLab)}
The TCLab \cite{park2020benchmark} consists of two heaters, each thermally coupled to a temperature sensor. The heater dynamics are described by the lumped-parameter model
\begin{align}\label{eq:ODE}
\nonumber
    m c_p \frac{d T_{H1}}{d t} &= U A(T_{\infty} - T_{H1}) + \epsilon \sigma A \bigl(T_{\infty}^4-T_{H1}^4\bigr) \notag\\
\nonumber
    &\qquad +Q_{C12} + Q_{R12} + Q_{\max1} q_1, \\
    m c_p \frac{d T_{H2}}{d t} &= U A(T_{\infty} - T_{H2}) + \epsilon \sigma A \bigl(T_{\infty}^4-T_{H2}^4\bigr) \notag\\
    &\qquad -Q_{C12} - Q_{R12} + Q_{\max2} q_2,
\end{align}
where $q_1, q_2 \in [0, 100]$ are the heater inputs, $T_\infty$ is the ambient temperature, and $Q_{C12} = U_s A_s (T_{H2} - T_{H1})$ and $Q_{R12} = \epsilon \sigma A_s \bigl(T_{H2}^4 - T_{H1}^4\bigr)$ are the convective and radiative heat transfers between the heaters, respectively.\footnote{For a description and an estimate of the TCLab's parameters see \cite{park2020benchmark}.} The sensor temperatures $T_{C1}, T_{C2}$ follow the heater temperatures with a first-order lag due to heat conduction with time constant $\tau_c$, i.e.,
\begin{equation} \label{eq:sensor}
    \tau_c \frac{d T_{Ci}}{d t} = T_{Hi} - T_{Ci}, \quad i \in [2],
\end{equation}
with $x = [T_{H1} \; T_{H2} \; T_{C1} \; T_{C2}]^\top\!$ and $u = [q_1 \; q_2]^\top\!$ denoting the full state and input vector respectively. Sampling \eqref{eq:ODE}--\eqref{eq:sensor} with a sampling period of $T_s$ and a zero-order hold on the input $u$, yields the discrete-time system $x_{k+1} = F(x_k,u_k)$.\\

\textit{Data collection: }
The data is recorded on the physical TCLab with sampling time $T_s = 1$\,s. In each experiment $j \in [M]$, the heater inputs are multisines
\begin{small}
    \begin{equation*}
        \!u_{i,k}^{(j)} = \min\!\left\{\!100, \,\frac{1}{2} \sum_{l=1}^{10} a_{il}^{(j)} \!\left(1 + \cos\left( \frac{2\pi k T_s}{P_l} + \varphi_{il}^{(j)} \right) \right) \!\right\}\!,\!\!
    \end{equation*}    
\end{small}\noindent
with $i \in [2]$, periods $P_l = 10 + 15(l-1)$\,s, random phases $\varphi_{il}^{(j)} \sim \mathcal{U}[0, 2\pi)$, and random amplitudes $a_{il}^{(j)} \geq 0$ normalized such that $\sum_{l} a_{il}^{(j)} =: a_i^{(j)}$. In each experiment, either of the heaters is switched off with a probability of 40\% such that the total amplitude $a_i^{(j)}$ is either 0 or 120. Each experiment lasts at most $400$\,s and is terminated early if a sensor temperature exceeds a randomly drawn upper limit. This yields trajectories of varying length and temperature range. The recorded experiment data are further split into a training set (70\%) and a test set (30\%).

\textit{Delay-embedding and lifting: }
Since only the sensor temperatures are measured, i.e., $y_k = h(x_k) = [x_{k,3} \; x_{k,4}]^\top$, the Koopman models are identified on the delay-embedded state $\zeta_k$ from \eqref{eq:delaystate} in Section~\ref{subsec:delay}. The delay embedding $\zeta_k$ and the input $u_k$, are lifted with the affine transformation $\Psi(\zeta) = [1 \; \zeta^\top]^\top$ and $\Psi^u(u) = [1 \; u^\top]^\top$, respectively, since the dynamics are close to affine in the operating range. With this choice, the linear predictor reduces to an ARX model, GeKo coincides with a bilinear predictor, since both span $\{1, \zeta, u, \zeta \otimes u\}$, and KCF corresponds to a sparse GeKo/bilinear predictor with a selection matrix $S$ that couples the input with $[1\; y^\top]^\top$. Consequently, the nonlinear input liftings that distinguish GeKo and KCF are therefore not exercised in this study. Algorithm~\ref{alg:koopmanLearning} is then applied to the training data with $\Psi_X$, $\Psi_Y$, and $V$ formed from $\Psi(\zeta_k)$, $\Psi(\zeta_{k+1})$, and $\Psi^u(u_k)$, respectively.

\begin{algorithm}[t]
    \caption{Fit (approximate) Koopman operator}\label{alg:koopmanLearning}
    \begin{algorithmic}[1]
        \Statex \textbf{Require:} Snapshot data $\{(y_k, u_k)\}_{k=0}^{N}$, $y_k \in \mathbb{R}^p$, $u_k \in \mathbb{U}$, number of delays $r_y,r_u \in \mathbb{N}_0$ with $r~=~\max(r_y, r_u)$, state lifting $\Psi = (\psi_1, \ldots, \psi_q)$, optional input lifting $\Psi^u = (\psi^u_1, \ldots, \psi^u_{q_u})$, Koopman model type~$\in~\{\text{linear EDMDc}, \text{bilinear EDMDc}, \text{GeKo}, \text{KCF}\}$.
        
        \State \textbf{Embed} delays: for $k =r, \ldots, N$,
        
        $\zeta_k = [y_k^\top\ \cdots\ y_{k-r_y}^\top\ \ u_{k-1}^\top\ \cdots\ u_{k-r_u}^\top]^\top$.

        \State \textbf{Lift} state data:

        $\begin{aligned}[t]
            \Psi_X &= [\Psi(\zeta_r)\ \cdots\ \Psi(\zeta_{N-1})],\\
            \Psi_Y &= [\Psi(\zeta_{r+1})\ \cdots\ \Psi(\zeta_N)].
        \end{aligned}$

        \State \textbf{Construct} input data matrix
        $U = [u_{r}\ \cdots\ u_{N-1}]$
        \Statex \textbf{Lift} input data, if required:

        $V = [\Psi^u(u_r)\ \cdots\ \Psi^u(u_{N-1})]$.

        \State \textbf{Identify} the selected Koopman model
        using the corresponding least-squares formulation
        \eqref{eq:lin_edmdc_ls}, \eqref{eq:bilin_edmdc_ls}, \eqref{eq:geko_ls},
        or \eqref{eq:kcf_est}.
    \end{algorithmic}
\end{algorithm}

\textit{Error metric:}
To assess the prediction quality, we compute two error metrics: the single-step error computed over single-step pairs, and the multi-step error computed over trajectory rollouts. Both are given by
\begin{equation*}
    \frac{1}{M} \sum_{i=1}^M \left(\frac{1}{N_i - r} \sum_{k = 1 + r}^{N_i} \Bigl\|\widehat{y}{}_k^{\,(i)} - y_k^{(i)}\Bigr\|_2 \right),
\end{equation*}
where $M$ is the number of trajectories, $N_i$ is the length of trajectory $i \in [M]$ and $r := \max(r_y, r_u)$ is the maximum delay. The predicted output $\widehat{y}{}_k^{\,(i)}$ is obtained by reprojecting the predicted lifted state $\widehat{z}{}_k^{\,(i)}$, which is trivial given our affine lifting. For the single-step error, each $\widehat{z}{}_k^{\,(i)}$ is predicted using the true previous outputs $\Psi\bigl(\zeta_{k-1}^{(i)}\bigr)$ and inputs $\Psi^u\bigl(u_{k-1}^{(i)}\bigr)$. For the multi-step error, the prediction is rolled out recursively over $N_i - r$ consecutive steps, starting from the true lifted outputs $\Psi\bigl(\zeta_r^{(i)}\bigr)$, driven by the true lifted input sequence $\bigl\{\Psi^u\bigl(u_{k}^{(i)}\bigr)\bigr\}{}_{k=r}^{N_i-1}\vphantom{\Bigl(}$.

\begin{figure}[t]
    \centering
    \includegraphics[width=8.6cm]{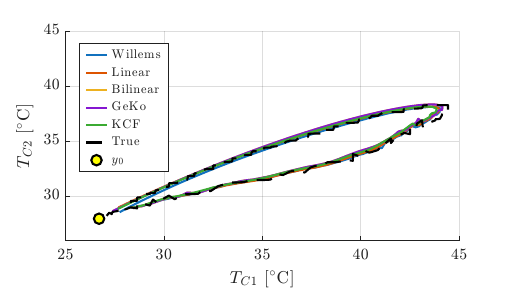}
    \caption{Exemplary phase portrait of the trajectories predicted by the different Koopman forms compared against the Willems' predictor.}
    \label{fig:phasePortrait}
\end{figure}

\textit{Effect of single-step vs. multi-step prediction: }
We apply Algorithm~\ref{alg:koopmanLearning} with $r_y=20$ past outputs and $r_u=10$ past inputs to a training set of fourteen trajectories ($2773\ s$ of data samples) and evaluate the resulting predictors on six trajectories. As a baseline, we use Willems' predictor~\cite{willems2005note,markovsky2008data} with a memory of $21$ seconds (to compare to the delay embedding) and a prediction horizon of $40$ seconds. Figure~\ref{fig:phasePortrait} shows an exemplary multi-step prediction, wherein we can observe that all predictors follow the measured trajectory closely, thereby capturing the system dynamics well within the range of operation. Table~\ref{tab:meanErrorTCLab} confirms this quantitatively. The single-step errors of all predictors fall below the sensor resolution of $0.32\,^\circ$C, which explains why they do not discriminate further between the models. Linear EDMDc achieves the smallest multi-step error, closely followed by KCF and Willems' with bilinear EDMDc and GeKo performing slightly worse. Since the heater inputs enter~\eqref{eq:ODE} affinely and the nonlinearity is mild, the additional input coupling of the bilinear forms offers no benefit here. Moreover, bilinear EDMDc and GeKo yield identical errors, since both span the same regressors for affine liftings.

\begin{table}[t]
    \centering
    \renewcommand\arraystretch{1.6}
    \caption{Comparison of the single-step and multi-step prediction mean error in $^{\circ}$C for the TCLab.} \label{tab:meanErrorTCLab}
    \begin{tabular}{@{}l@{\quad}c@{\quad}c@{\quad}c@{\quad}c@{}}
        \thickhline 
        \textbf{Mean error} & \textbf{Willems'} & \textbf{Linear} & \textbf{Bilinear}/ \textbf{GeKo}\footnotemark & \textbf{KCF} \\
        \hline
        Single-Step & 0.13 & 0.13 & 0.14 & 0.13 \\
        Multi-Step  & 0.36 & 0.35 & 0.5  & 0.36 \\
        \thickhline  
    \end{tabular}
\end{table}
\footnotetext{Identical by construction for $\Psi^u (u) = [1, u^\top]^\top$.}

\begin{figure}[t]
    \centering
    \includegraphics[width=8.6cm]{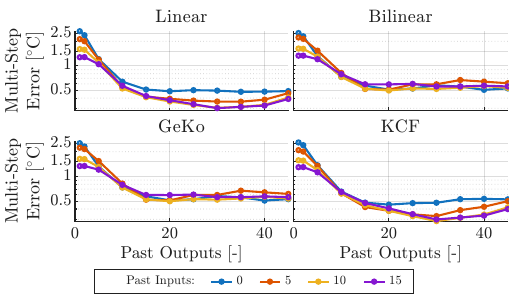}
    \caption{Multi-step error computed for varying delay embeddings.}
    \label{fig:delaySweepMulti}\vspace{-2pt}
\end{figure}

\begin{figure}[t]
    \centering
    \includegraphics[width=8.6cm]{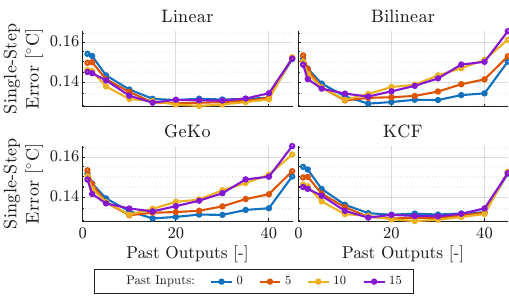}
    \caption{Single-step error computed for varying delay embeddings.}
    \label{fig:delaySweepOne}
\end{figure}

\textit{Effect of delay embedding: }
To study the effect of the delay embedding on the predictor performance, we vary the number of input and output delays. From Figure~\ref{fig:delaySweepMulti}, we can observe that the multi-step error decreases up to $r_y=20$, and then levels off for all Koopman forms. In contrast, the single-step error first decreases for all models, but then increases again for bilinear EDMDc and GeKo (identical here), see Figure \ref{fig:delaySweepOne}. This indicates overfitting, since their number of regressors grows with both delays. Overall, the input delays have only minor impact on the prediction accuracy for both the multi- and single-step error.

\begin{figure}[t]
    \centering
    \includegraphics[width=8.6cm]{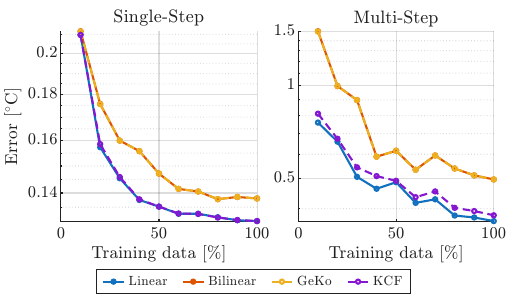}
    \caption{One- and multi-step error for an increasing amount of training data.}
    \label{fig:trainingSizeSweep}\vspace{-10pt}
\end{figure}

\textit{Effect of the number of training samples: } To investigate the influence of the training data size on the Koopman forms, the predictors are trained on uniformly drawn random subsets of the $2479$ single-step pairs across all training trajectories, and the errors are averaged over five draws. From Figure \ref{fig:trainingSizeSweep}, we can observe that the dataset size can be reduced by up to 60\%, which corresponds to a reduction of $\approx 1660$ data points, before the predictors start to degrade noticeably. For small datasets, the performance of all predictors degrade. While linear EDMDc and KCF remain more robust, Bilinear EDMDc and GeKo degrade more strongly since their larger number of regressors require more data for an accurate estimate. Since the required amount of data depends on how well the training data captures the relevant dynamics, optimal experiment design~\cite{pronzato2008optimal} could further reduce it.

\subsection{Simulated TCLab with Fan}
\begin{figure}[t]
    \centering
    \includegraphics[width=8.6cm]{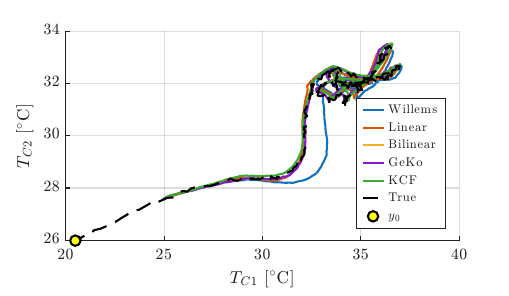}
    \caption{Exemplary phase portrait of the predicted trajectory rollouts for the simulated TCLab with a fan controlled by the additional input $u_{\mathrm{fan}}$.}
    \label{fig:fanPhasePortrait}
\end{figure}

Since the structure of the Koopman models has little effect on the TCLab in the operating range of $20^\circ C$--$70 ^\circ C$, we extend the simulation model \eqref{eq:ODE}--\eqref{eq:sensor} with a fan controlled by an additional input $u_{\mathrm{fan}}$ which bilinearly enters through the convective heat transfer to the ambient as
\begin{equation} \label{eq:inputBilinearity}
    U_c(u_{\mathrm{fan}}) := U + dU\, u_{\mathrm{fan}},
\end{equation}
with $dU$ denoting the increase in the heat transfer coefficient at max fan speed and $u_{\mathrm{fan}} \in [0,1]$. The fanned TCLab is treated as a noise-free process whose measurements are corrupted by additive zero-mean Gaussian white noise with standard deviation $0.05^\circ C$. From this extended system, we generate fourteen trajectories and again fit the Koopman forms according to Algorithm~\ref{alg:koopmanLearning}. Figure~\ref{fig:fanPhasePortrait} shows that Willems' predictor now deviates clearly from the true trajectory, whereas all Koopman forms follow it more closely. This is reflected in the multi-step error (Table~\ref{tab:meanErrorTCLabFan}); the bilinear forms achieve almost three times smaller error than linear EDMDc, and almost four times smaller error than Willems' predictor. The single-step errors, on the other hand, are nearly identical for all predictors and close to the noise standard deviation.

The fan enters~\eqref{eq:ODE} through the products $u_{\mathrm{fan}}(T_\infty - T_{Hi})$. Since the heater temperatures are approximately linear in $\zeta_k$, these products are captured by the regressors $\zeta_k \otimes u_k$ of bilinear EDMDc and GeKo, which therefore achieve the smallest multi-step error. Linear EDMDc can only capture an average input effect, KCF couples the input only with $y$, and Willems' predictor is purely linear; hence these three are less accurate. Since these structural differences are small within a single step, they only become visible in the multi-step error.

\begin{table}[t]
    \centering
    \renewcommand\arraystretch{1.6}
    \caption{Comparison of the single-step and multi-step prediction mean error for the simulated TCLab with fan.} \label{tab:meanErrorTCLabFan}
    \begin{tabular}{@{}l@{\quad}c@{\quad}c@{\quad}c@{\quad}c@{}}
        \thickhline 
        \textbf{Mean error} & \textbf{Willems'} & \textbf{Linear} & \textbf{Bilinear}/ \textbf{GeKo} & \textbf{KCF} \\
        \hline
        Single-Step & 0.08 & 0.08 & 0.07 & 0.07 \\
        Multi-Step  & 0.52 & 0.35 & 0.12 & 0.18 \\
        \thickhline  
    \end{tabular}
\end{table}

\subsection{Discussion}

\textit{Choice of observables:} With delays, we observed that affine liftings are sufficient for the TCLab. Richer dictionaries increase the number of regressors quickly, especially for the bilinear forms which multiply the lifted state by each input, which, without regularization, often leads to overfitting \cite{nuske2023finite}. From a Koopman-theoretic perspective, the choice of observables involves a trade-off between finding a sufficiently rich set that is approximately Koopman invariant and keeping the number of regressors manageable. Increasing the dictionary size does not necessarily improve the prediction accuracy.

\textit{Single-step vs. multi-step prediction:} In all experiments, we observe that the single-step prediction errors are nearly identical, whereas the multi-step errors differ by up to roughly a factor of four. This highlights the fact that a good single-step predictor does not necessarily perform well for longer horizons when the identified system is iterated directly. Consequently, hyperparameters such as delays and observables should be tuned based on the intended prediction horizon, e.g., by cross-validation or by using a separate validation set, as done in this work.

\textit{Choice of Koopman form:} The choice of the Koopman-based modelling approach depends on the underlying system. While the more general formulations can capture couplings between the lifted state and input, linear EDMDc might be sufficient if the input enters affinely, and it provides an attractive structure for applications such as model predictive control (MPC). Hence, more complex Koopman formulations do not always provide a clear advantage over simpler models.

\textit{Scope for future work:} The TCLab provides an accessible and reproducible first benchmark, on which the effects of delay embedding, data, and evaluation metrics can be studied in isolation. Building on these results, future work will extend the comparison to strongly nonlinear real-world systems, such as the rotary inverted pendulum~\cite{dahdah_2024}, and to established nonlinear system identification benchmarks~\cite{bench26}, for which \bname provides a common framework. Future investigations will also consider nonlinear input liftings $\Psi^u$, for which GeKo no longer reduces to bilinear EDMDc. Another direction might be to include kernel-based Koopman approximations, for which explicit deterministic approximation error bounds can be derived \cite{bold2025kernel}.
\section{Conclusion}\label{sec:conclusion}
In this paper, we implemented and compared four Koopman-based control models, namely linear EDMDc, bilinear EDMDc, GeKo, and KCF, on the TCLab, a real-world system of two heaters that are thermally coupled by convection and radiation. We investigated how delay embeddings and the number of training samples influence the prediction accuracy. Through a simulated extension of the TCLab with an additional bilinear fan input, we further showed that bilinear EDMDc, GeKo, and KCF outperform the other models based on Willems' fundamental lemma and linear EDMDc in multi-step prediction, since their structure enables us to accurately capture the bilinear input dependence. To support reproducibility, we provide the implementation as modular \textsc{Matlab} tool \bname. Future research will extend the benchmark to more nonlinear systems and the toolbox to further Koopman forms and liftings.

\bibliographystyle{ieeetr}
\bibliography{bibliography}
\end{document}